\documentclass[twocolumn,showpacs,preprintnumbers,amsmath,amssymb,prb,superscriptaddress]{revtex4-2}
\usepackage{graphicx}
\usepackage{dcolumn}
\usepackage{bm}
\usepackage{color} 
\usepackage[normalem]{ulem} 

\usepackage{hyperref}
\hypersetup{
  colorlinks   = true,
  urlcolor     = blue, 
  linkcolor    = blue, 
  citecolor   = blue
}
\usepackage[all]{hypcap}
\usepackage{xspace}
\usepackage{float}
\usepackage{placeins}

\newcommand{\Tcoh}{$T_{coh}$\xspace}

\newcommand{\Tc}{$T_c$\xspace}
\newcommand{\EF}{$E_{\rm F}$\xspace}
\newcommand{\EB}{$E_{B}$\xspace}

\newcommand{\CeCoIn}{CeCoIn$_5$\xspace}

\newcommand{\CeCoInNix}{Ce(Co$_{1-x}$Ni$_{x}$)In$_5$\xspace}

\newcommand{\cf}{$c \textrm{-} f$\xspace}
\newcommand{\OC}{$\sigma_1(\omega)$\xspace}

\newcommand{\OCunit}{$\Omega^{-1}{\rm cm}^{-1}$\xspace}
\newcommand{\DC}{$\sigma_{DC}$\xspace}

\newcommand{\R}{$R(\omega)$\xspace}

\newcommand{\hn}{$h\nu$\xspace}

\begin{document}

\title{
Spectroscopic study on the relation between the \cf hybridization and Planckian metallicity in Ni-substituted CeCoIn$_5$
}
\author{Reo Miyagawa}
\email{u092456c@ecs.osaka-u.ac.jp}
\affiliation{Graduate School of Science, The University of Osaka, Toyonaka, Osaka 560-0043, Japan}
\author{Kaito Nishihara}
\affiliation{Graduate School of Science, The University of Osaka, Toyonaka, Osaka 560-0043, Japan}
\author{Yitong Chen}
\affiliation{Graduate School of Science, The University of Osaka, Toyonaka, Osaka 560-0043, Japan}
\author{Rentaro Okamoto}
\affiliation{Graduate School of Science, The University of Osaka, Toyonaka, Osaka 560-0043, Japan}
\author{Ryunosuke Takahashi}
\affiliation{Graduate School of Science, The University of Osaka, Toyonaka, Osaka 560-0043, Japan}
\author{Takuto Nakamura}
\affiliation{Graduate School of Frontier Biosciences, The University of Osaka, Suita, Osaka 565-0871, Japan}
\affiliation{Graduate School of Science, The University of Osaka, Toyonaka, Osaka 560-0043, Japan}
\author{Yoshiyuki Ohtsubo}
\affiliation{National Institutes for Quantum Science and Technology (QST), Sendai, Miyagi 980-8579, Japan}
\author{Miho Kitamura}
\affiliation{National Institutes for Quantum Science and Technology (QST), Sendai, Miyagi 980-8579, Japan}
\author{Hideaki Iwasawa}
\affiliation{National Institutes for Quantum Science and Technology (QST), Sendai, Miyagi 980-8579, Japan}
\author{Koji Horiba}
\affiliation{National Institutes for Quantum Science and Technology (QST), Sendai, Miyagi 980-8579, Japan}
\author{Tatsuhiko Kanda}
\affiliation{Japan Synchrotron Radiation Research Institute (JASRI), Sayo, Hyogo 679-5198, Japan}
\author{Akira Yasui}
\affiliation{Japan Synchrotron Radiation Research Institute (JASRI), Sayo, Hyogo 679-5198, Japan}
\author{Kenichi Ozawa}
\affiliation{Institute of Materials Structure Science, High Energy Accelerator Research Organization (KEK), Tsukuba, Ibaraki 305-0801, Japan}
\author{Kiyohisa Tanaka}
\affiliation{Institute for Molecular Science, Okazaki, Aichi 444-8585, Japan}
\author{Ryosuke Koizumi}
\affiliation{College of Science, Ibaraki University, Mito, Ibaraki 310-8512, Japan}
\author{Teppei Takahashi}
\affiliation{College of Science, Ibaraki University, Mito, Ibaraki 310-8512, Japan}
\author{Makoto Yokoyama}
\affiliation{College of Science, Ibaraki University, Mito, Ibaraki 310-8512, Japan}
\author{Shin-ichi Kimura}
\email{sk@kimura-lab.com}
\affiliation{Graduate School of Frontier Biosciences, The University of Osaka, Suita, Osaka 565-0871, Japan}
\affiliation{Graduate School of Science, The University of Osaka, Toyonaka, Osaka 560-0043, Japan}
\affiliation{Institute for Molecular Science, Okazaki, Aichi 444-8585, Japan}
\date{\today}
\begin{abstract}
The relationship among superconductivity, Planckian metallicity, and the underlying electronic structure is an important question in quantum-critical systems.
In the heavy-fermion superconductor \CeCoIn, Ni substitution progressively suppresses superconductivity, which disappears at $x=0.25$, while the Planckian metallicity persists throughout the substitution range.
To clarify how the electronic structure evolves with Ni substitution, we performed optical conductivity, Ce~$3d$ hard X-ray photoemission spectroscopy (HAXPES), and Ce~$4d-4f$ resonant angle-resolved photoemission spectroscopy (ARPES) measurements.
The results reveal enhanced \cf hybridization, accompanied by an expansion of the Fermi surface and a shift in the band dispersion.
Taken together, these changes suggest an enhancement of the dimensionless Kondo coupling intensity, $J_{cf} D_c$(\EF), through the combined effects of \cf hybridization and the conduction-electron density of states, potentially driving the system toward the itinerant regime.
Our findings show that superconductivity can be suppressed despite persistent Planckian metallicity, highlighting the importance of the evolving electronic structure in understanding superconductivity in quantum-critical metals. 
\end{abstract}

\maketitle

\section{INTRODUCTION}

In Ce-based heavy-fermion compounds, the ground state is governed by the competition between the Kondo effect, which screens the localized $4f$ moments, and the Ruderman--Kittel--Kasuya--Yosida (RKKY) interaction, which favors magnetic order. 
Both energy scales are governed by the dimensionless coupling $J_{cf} D_c(E_{\rm F})$, where $J_{cf}$ is the effective exchange coupling arising from the hybridization $V$ between the conduction and $4f$ electrons located at $\varepsilon_f$. 
In the limit where the contribution from the doubly occupied $4f$ state is negligible, $J_{cf}$ is approximately given by $J_{cf} \propto V^{2}/|\varepsilon_f|$. 
Here, $D_c$($E_{\rm F}$) denotes the conduction-electron density of states at the Fermi level (\EF). 
This dimensionless coupling characterizes the competition between Kondo screening and RKKY interactions in the Doniach phase diagram~\cite{doniach1977}.
The phase diagram places a quantum critical point (QCP) between the magnetically ordered and the paramagnetic heavy-Fermi-liquid states, and unconventional superconductivity frequently emerges in its vicinity, where magnetic fluctuations are strong~\cite{lohneysen2007,gegenwart2008,mathur1998,monthoux2007}.
A typical heavy-fermion material located at the QCP is \CeCoIn.

\begin{figure}[tbp]
  \centering
  \includegraphics[width=\linewidth]{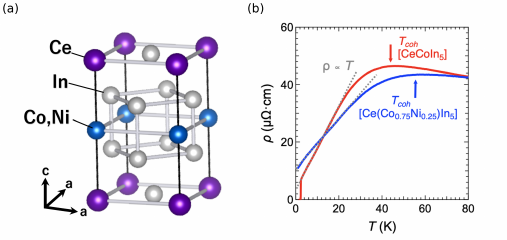}
  \caption{
  (a) Crystal structure of \CeCoInNix. 
  CeIn$_{3}$ layers and (Co,Ni)In$_{2}$ layers are stacked alternately along the $c$ axis. 
  (b) Temperature dependence of the electrical resistivity of \CeCoInNix for $x=0$ and $0.25$. 
  The arrows mark the coherence temperature \Tcoh, and the dotted lines indicate $\rho \propto T$ as a guide to the eye.
  }
  \label{fig:1}
\end{figure}

\CeCoIn, which crystallizes in the tetragonal HoCoGa$_{5}$-type structure ($P4/mmm$, Fig.~\ref{fig:1}(a)), is a prototypical quantum-critical heavy-fermion superconductor with a superconducting transition temperature \Tc~=~2.3~K~\cite{petrovic2001}.
In the normal state, the resistivity is linear in temperature from just above \Tc up to about 20~K~\cite{sidorov2002,paglione2003}, a behavior that is often discussed in connection with Planckian dissipation~\cite{hartnoll2022,bruin2013,legros2019,chang2023}.
Recently, it is reported that, in an iron chalcogenide superconductor, the conduction channel showing Planckian dissipation mainly carries the superconducting condensate, as revealed by the spectral weight transfer in the optical conductivity [$\sigma_1(\omega)$] spectra~\cite{romero2026}.
It is important to examine whether a similar relation between the Planckian dissipation and superconductivity holds in a heavy-fermion system.

The Ni-substituted material, \CeCoInNix, is an ideal system to check the relation between Planckian dissipation and superconductivity in heavy-fermion materials because the Planckian-metallic behavior remains with increasing Ni content in $x \leq 0.25$~\cite{yokoyama2019,sakai2022,yashiro2024}, even though the superconductivity disappears at $x \sim 0.25$~\cite{otaka2016}.
In the $x$ dependence of the electrical resistivity shown in Fig.~\ref{fig:1}(b), the coherence temperature \Tcoh increases from 46 to 60~K with increasing $x$, and below \Tcoh both compositions show the $T$-linear resistivity that is a characteristic of a Planckian metal~\cite{koizumi2026}.
With increasing $x$, the antiferromagnetic correlations are homogeneously suppressed~\cite{sakai2022} and the carrier density increases to about twice the value of \CeCoIn at $x=0.25$ ~\cite{koizumi2026}.
These experimental facts suggest that the relation among the Planckian metallicity, superconductivity, and the \cf hybridization strength is key to understanding the requirement for the appearance of the superconductor.
The electronic-structure investigation will provide important information for the relation.

The electronic structure of the parent compound, \CeCoIn, has been investigated so many times with angle-resolved photoemission spectroscopy (ARPES)~\cite{koitzsch2009,chen2017,jang2020,kurleto2021,maksimovic2022}, de Haas--van Alphen measurement~\cite{settai2001,hall2001,mccollam2005,capan2010,polyakov2012}, and \OC~\cite{singley2002,mena2005,burch2007,scheffler2013,okamura2015,lee2023,lee2024,shi2025}.
The change in the electronic structure due to substitution of In by Cd or Sn has also been reported to shift the middle-infrared (mid-IR) peak in the \OC spectrum in opposite directions, suggesting a change in the \cf hybridization strength~\cite{lee2024}.
However, the electronic-structure change with Ni substitution to Co has not been reported.

In this paper, to investigate the relation among the Planckian character, superconductivity, and \cf hybridization, we studied the change in the electronic structure of \CeCoInNix ($x$~=~0, 0.125, and 0.25) with $x$ by using \OC, Ce~$3d$ XPS with 8-keV photons (HAXPES), and Ce $4d-4f$ resonant ARPES. 
The results show that both the \cf hybridization strength and the conduction-electron density increase monotonically with Ni substitution, suggesting that the system evolves toward the itinerant $4f$ electron side. 
The Planckian metallicity persists, whereas superconductivity is progressively suppressed with Ni substitution. 
This contrast highlights the robustness of Planckian metallicity against the increase in \cf hybridization intensity and the carrier density due to Ni substitution and the sensitivity of superconductivity to the accompanying changes in the electronic structure.

\section{EXPERIMENTAL METHODS}

Single crystals of \CeCoInNix ($x$~=~0, 0.125, and 0.25) were grown by the In self-flux method~\cite{canfield1992}.

The \OC spectra were obtained by the Kramers--Kronig analysis of near-normal reflectivity [$R$($\omega$)] spectra, which experimental and analytical methods are described in Appendix A1 in detail. 
The obtained \R spectra are shown in Appendix B.

Bulk-sensitive Ce 3$d$ HAXPES spectra were measured at the photon energy of about 8~keV with the energy resolution of about 180~meV. The detailed experimental and analytical methods are described in Appendix A2.

The Ce~$4d-4f$ resonant ARPES has been performed with the photon energy of 122~eV at the temperature of less than 10~K to investigate the band structure. 
The detailed experimental methods are shown in Appendix A3.

\section{RESULTS}

\subsection{Optical conductivity}

\begin{figure*}[tbp]
  \centering
  \includegraphics[width=0.88\linewidth]{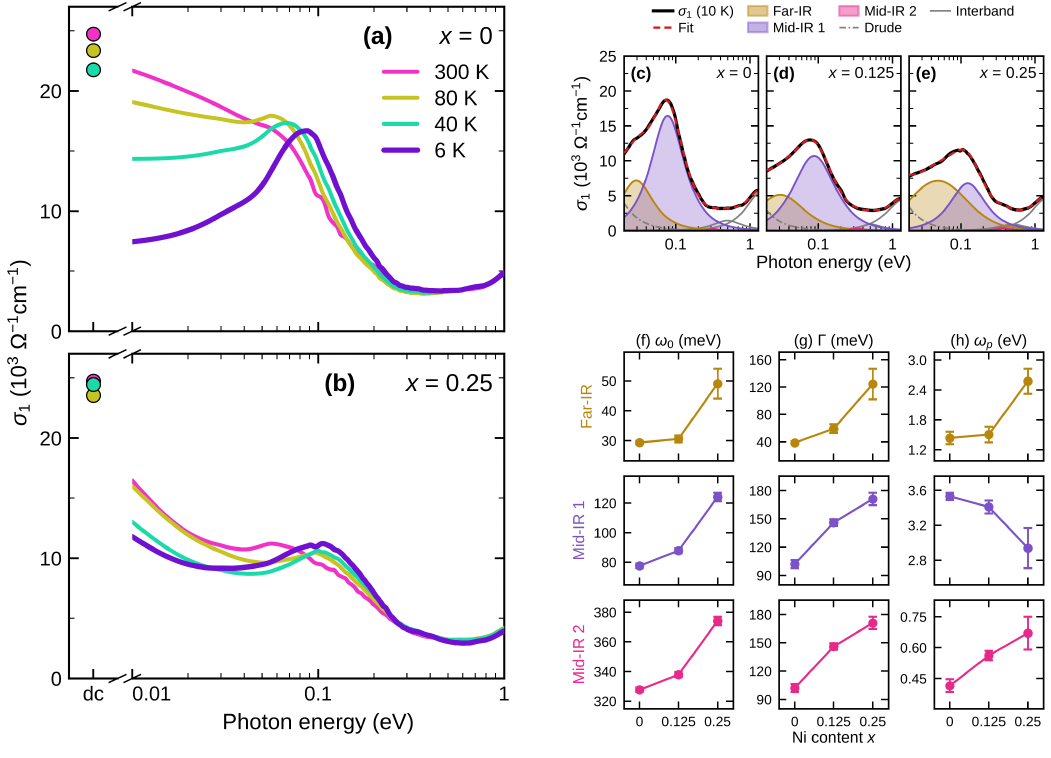}
  \caption{
  Temperature dependence of \OC spectra of \CeCoInNix at $x=0$ (a) and $0.25$ (b), which are derived from the Kramers-Kronig analysis of reflectivity spectra shown in Appendix B. 
  The symbols at the left end indicate the direct current conductivity \DC = 1/$\rho$, which is plotted separately from the photon-energy axis. 
  The values of \DC at 6~K that exceed the vertical range are not shown. 
  Drude--Lorentz analysis of \OC at 10~K for (c) $x$~=~0, (d) $x$~=~0.125, and (e) $x=0.25$. 
  Black solid lines: experiment; red dashed lines: total fit; shaded areas: far-IR peak and mid-IR peaks 1 and 2; gray dash-dotted lines: Drude component; gray solid lines: interband transitions. 
  (f)--(h) $x$ dependence of the fitting parameters of the far-IR peak, mid-IR peak 1, and mid-IR peak 2: (f) center energy $\omega_{0}$, (g) width $\Gamma$, and (h) plasma frequency $\omega_{p}$, the square of which corresponds to the oscillator strength. 
  The error bars represent the uncertainties of the fit.
  }
  \label{fig:2}
\end{figure*}

\OC spectra of \CeCoInNix ($x=0$ and $0.25$) are shown in Figs.~\ref{fig:2}(a) and \ref{fig:2}(b). 
For $x=0$, \OC at 300~K exhibits a broad Drude-like response, characterized by a monotonic increase toward lower energies.
On cooling, the magnitude of \OC below 0.05~eV decreases, and a peak centered at 0.07--0.08~eV grows; at 10~K the peak height reaches 1.9~$\times$~10$^{4}$~\OCunit near 0.075~eV.
This transfer of spectral weight from low energy to a finite-energy peak reflects the formation of the hybridization gap and the development of the mid-IR peak, which arises from transitions into the unoccupied hybridized states with $4f$ character~\cite{okamura2007,kimura2013,kimura2016,kimura2021}.
The same change occurs for $x=0.25$, but the low-temperature peak is located near 0.1~eV, and its height is 1.2~$\times$~10$^{4}$~\OCunit, which is slightly higher in energy and lower in intensity than those of $x=0$.
At around 0.35~eV for $x=0.25$, a tiny shoulder appears at low temperatures, attributed to the unoccupied \cf hybridization states with Ce~$4f_{7/2}$, which is the spin-orbit partner of the peak at 0.1~eV, originating from the $4f_{5/2}$ state ($^{2}F_{5/2}$).
The direct current conductivity [$\sigma_{DC}$] is shown at the left end of Figs.~\ref{fig:2}(a) and \ref{fig:2}(b) for comparison.
In the energy region below the mid-IR peak, the spectral shape at low temperatures of $x=0.25$ is completely different from that of $x=0$; \OC increases with decreasing photon energy in $x=0.25$, but is opposite in $x=0$.
This suggests that the coherent peak at \EF for $x=0$ is much sharper than that for $x=0.25$.
Actually, the Drude shape of $x=0$ appears below $\sim 5~{\rm meV}$~\cite{shi2025}, which is out of our accessible energy range.

Figures~\ref{fig:2}(c)--\ref{fig:2}(e) show the comparison of \OC spectra at 10~K for the three compositions, $x=0, 0.125$, and $0.25$.
With increasing $x$, the peak shifts to higher energy, decreases in height, and broadens.
The mid-IR peak is generally understood to shift to higher energies with increasing \cf hybridization strength~\cite{kimura2016}.
The shift to higher energy therefore indicates that the hybridization is enhanced by Ni substitution. 
In addition, a tiny shoulder at $0.35~{\rm eV}$, originating from the \cf hybridized bands with Ce~$4f_{7/2}$ is visible only for $x=0.25$, providing further evidence for enhanced \cf hybridization.
The broadening with increasing $x$ is also consistent with an increase in the \cf hybridization intensity, with the width $\Delta$ = $\pi V^{2} D_c$($E_{\rm F}$). 
A similar change has been reported for electron doping by Sn substitution on the In site. In contrast, the mid-IR peak moves toward lower energy and narrows with hole doping by Cd substitution~\cite{lee2024}. 
Since Ni substitution on the Co site also corresponds to electron doping, our results are consistent with the picture that electron doping enhances the \cf hybridization.

To separate the components, the spectra at 10~K were fitted with a Drude-Lorentz model consisting of one Drude term and five Lorentz oscillators [Figs.~\ref{fig:2}(c)--\ref{fig:2}(e)], whose function is shown in Appendix A1. The fitting function consists of a peak below 50~meV (far-IR peak) corresponding to the energy gap due to the \cf hybridization with a peak energy of 2$V$, two mid-IR peaks ($^{2} F_{5/2}$ and $^{2} F_{7/2}$), and two higher-energy interband transitions.
The $x$ dependence of the fitting parameters is shown in Figs.~\ref{fig:2}(f)--\ref{fig:2}(h). 
These figures indicate that both the far-IR peak and mid-IR peak 1 shift to higher energy with increasing $x$, pointing to an increase in the \cf hybridization strength.

To summarize the \OC spectra with Ni substitution, 
(i) the mid-IR peak shifts to higher energy (from 75~meV to 100~meV), 
(ii) the far-IR peak, i.e., the hybridization gap, also shifts to higher energy (from 30~meV to 50~meV), and 
(iii) the reduction in the Drude weight at low temperatures becomes smaller, while the spectral weight is recovered at higher energies. 
All three observations indicate that the \cf hybridization energy $V$ is enhanced, implying an increase in the \cf hybridization strength $J_{cf} \propto V^{2}/|\varepsilon_f|$.

\subsection{Ce~$3d$ HAXPES}

\begin{figure*}[tbp]
  \centering
  \includegraphics[width=\linewidth]{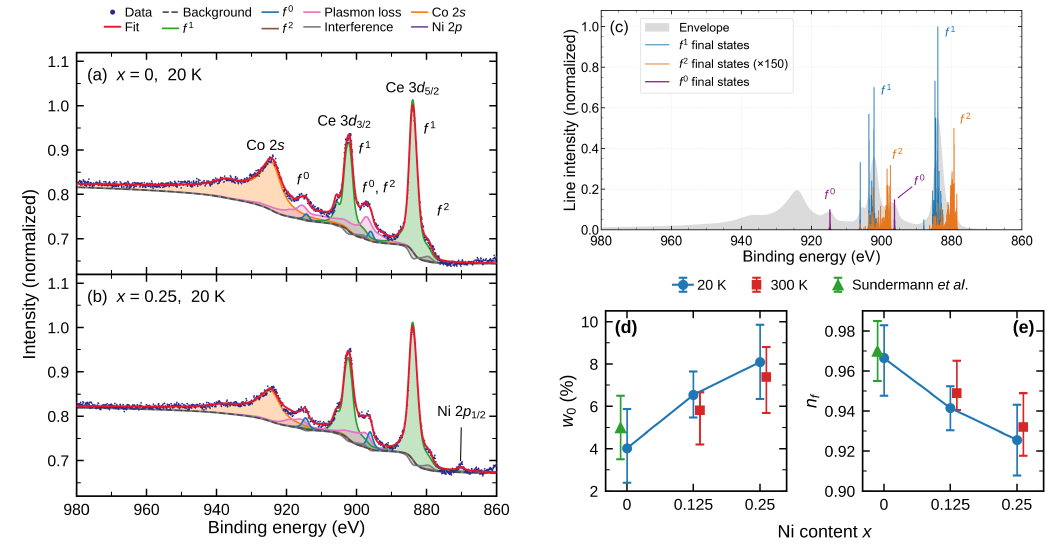}
  \caption{
  Ce~$3d$ core-level spectra (\hn = 7936~eV, 20~K) and configuration-interaction (CI) analysis for \CeCoInNix of $x=0$ (a) and $0.25$ (b). 
  The experiment (dots), fit (red), background (dashed), and individual components ($f^{0}$, $f^{1}$, $f^{2}$, interference term, plasmon loss, Co~$2s$, and Ni~$2p$) are shown; the components are plotted on top of the background. 
  The Ni~$2p_{1/2}$ peak appears at $\sim870~{\rm eV}$ for $x=0.25$. 
  (c) Line spectra of the $f^{1}$ (blue), $f^{2}$ (orange, $\times150$), and $f^{0}$ (purple) final states before convolution for $x=0$, and the convolved envelope (gray). 
  The structure at $\sim895~{\rm eV}$ contains the $f^{2}$ final states of $3d_{3/2}$ in addition to the $f^{0}$ final state of $3d_{5/2}$. 
  (d) $f^{0}$ weight $w_{0}$ and (e) $4f$ occupancy $n_f$ in the ground state as a function of $x$. 
  Blue circles: 20~K; red squares: 300~K analyzed by the same procedure (for $x=0.25$, the average of two measurements); green triangles: previous result for \CeCoIn~\cite{sundermann2016}.
  }
  \label{fig:3}
\end{figure*}

Figures~\ref{fig:3}(a) and \ref{fig:3}(b) show the Ce~$3d$ HAXPES spectra for $x=0$ and $0.25$, respectively, measured at 20~K, together with the results of the analysis described below.
Both the $3d_{5/2}$ component at the binding energy ($E_B$) of $\sim884~{\rm eV}$ and the $3d_{3/2}$ component at $\sim902~{\rm eV}$ consist of three components of a main $f^{1}$ final-state peak, an $f^{2}$ shoulder on the low-\EB side, and weak $f^{0}$ structures on the high-\EB side.
The $f^{0}$ structures appear relatively stronger for $x=0.25$. 
A Ni~$2p_{1/2}$ peak is observed at $\sim870~{\rm eV}$ only for $x=0.25$, and the broad structure at $\sim925~{\rm eV}$ is the Co~$2s$ core level. 
The apparent $f^{0}$ intensity does not directly represent the $f^{0}$ weight in the ground state for two reasons: final-state intensity redistribution and overlap with the plasmon satellite of the $f^{1}$ main peak. 
The plasmon satellite is located approximately 13~eV above the $f^{1}$ peak and overlaps with the $f^{0}$ region (Appendix C). 
We therefore reproduced the whole spectrum, including the plasmon loss, by a configuration-interaction (CI) calculation.
The interference term is the difference between the total spectrum and the sum of the three components obtained by projecting the initial state onto the $4f$-number subspaces, i.e., the cross terms of amplitudes starting from different configurations. 
Figure~\ref{fig:3}(c) shows the line spectra before convolution for $x=0$: the $f^{1}$ and $f^{2}$ final states are split into many multiplet lines spread over several eV, whereas the $f^{0}$ final state appears as two lines separated by $(5/2)\zeta_{3d}=18.5~{\rm eV}$ ($\zeta_{3d}$: spin-orbit coupling constant of the Ce~$3d$ core level).

Figures~\ref{fig:3}(d) and \ref{fig:3}(e) summarize the $f^{0}$ weight ($w_{0}$) and $4f$ occupancy ($n_f$) obtained by applying the same procedure to the three Ni compositions (the CI parameters are shown in Appendix D). 
For $x=0$, the obtained values are $w_{0}=4.0\pm1.7~\%$ and $n_f=0.967\pm0.018$, in good agreement within the error with a previous HAXPES study of \CeCoIn ($w_{0}=5.0\pm1.5~\%$, $n_f\sim0.97$)~\cite{sundermann2016}. 
With Ni substitution, $w_{0}$ ($n_f$) monotonically increases (decreases) to $6.5\pm1.1~\%$ ($0.942\pm0.011$) for $x=0.125$ and $8.1\pm1.8~\%$ ($0.926\pm0.018$) for $x=0.25$. 
The values obtained at $300~{\rm K}$ for $x=0.125$ and $0.25$ are consistent with those at $20~{\rm K}$ within the error, so no significant temperature dependence is observed in this range. 
The increase in $w_{0}$ and the decrease in $n_f$ indicate a slight shift in the Ce valence from trivalent toward tetravalent, implying enhanced itinerancy of the $4f$ electrons, as expected for stronger \cf hybridization. 
This interpretation is consistent with the increase in $J_{cf}$ observed in \OC, and is further supported by the weakening of antiferromagnetic correlations observed in the NMR/NQR measurements~\cite{sakai2022}, which may be understood in terms of an evolution away from the quantum critical point within the Doniach picture. 
It should be noted that the absolute value of $w_{0}$ has a large uncertainty; the conclusion of this section is therefore based on the relative change among the three compositions, which were measured and analyzed under the same conditions.

\subsection{Ce~$4d-4f$ resonant ARPES}

\begin{figure*}[tbp]
  \centering
  \includegraphics[width=\linewidth]{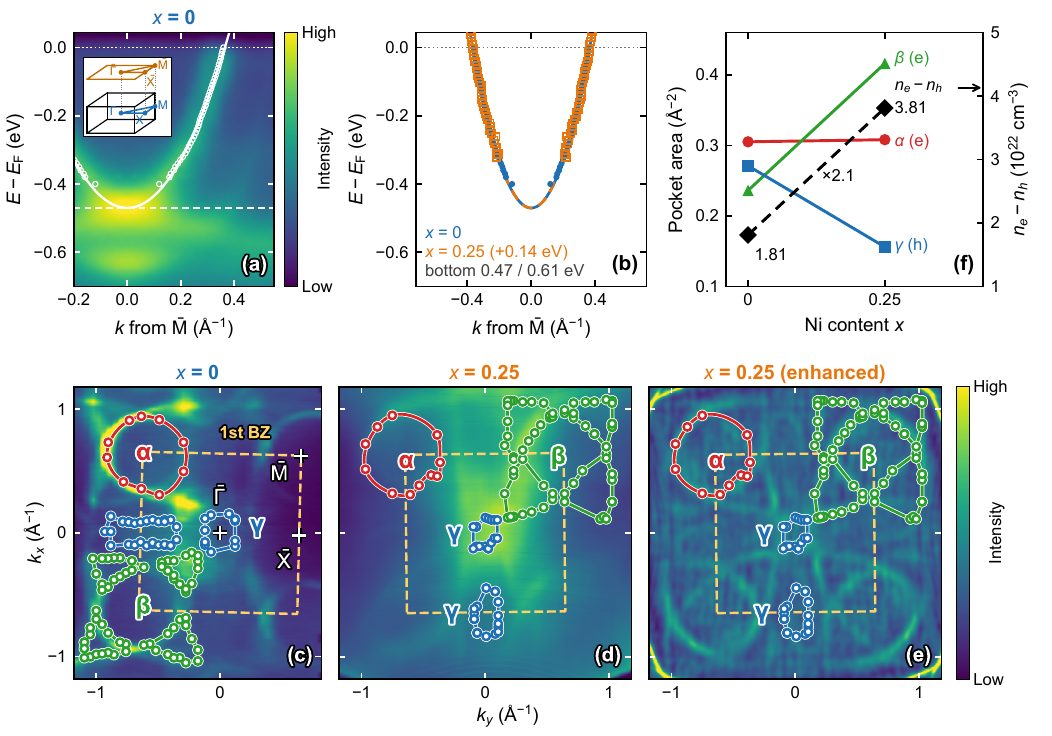}
  \caption{
  (a), (b) Band dispersion near $\bar{\mathrm{M}}$ along the $\bar{\mathrm{M}}$--$\bar{\mathrm{X}}$ direction ($\alpha$ band, $h\nu$ = 122~eV). 
  (a) ARPES intensity for $x=0$. 
  White circles: MDC peak positions; solid line: parabolic fit; dashed line: band bottom (0.47~eV). 
  Inset: bulk Brillouin zone (BZ) and (001) surface BZ. 
  (b) MDC peak positions and parabolic fits for $x=0$ (blue) and $x=0.25$ (orange); the $x=0.25$ data are shifted by 0.14~eV. 
  The band bottoms are 0.47 and 0.61~eV for $x=0$ and $0.25$, respectively. 
  (c)--(e) Fermi-surface maps obtained from the intensity near \EF, shown with the traced pocket contours. 
  (c) $x=0$; (d) and (e) $x=0.25$, where (e) is enhanced by row normalization and the two-dimensional curvature method~\cite{zhang2011}. 
  The dashed square indicates the first surface BZ centered at $\bar{\Gamma}$. 
  $\alpha$ and $\beta$ are electron pockets, and $\gamma$ is a hole pocket. 
  (f) Areas of the electron pockets $\alpha$ and $\beta$ and the hole pocket $\gamma$ (left axis), and the difference between the electron and hole densities, $n=n_e-n_h$, obtained from Eq.~\eqref{eq:1} (right axis). 
  }
  \label{fig:4}
\end{figure*}

Finally, we use Ce~$4d-4f$ resonant ARPES to investigate the evolution of the band dispersion and Fermi surface with Ni substitution, and to estimate the corresponding changes in carrier density. 
The conduction-band dispersion near the $\bar{\mathrm{M}}$ point for $x=0$ is shown in Fig.~\ref{fig:4}(a). 
The inset illustrates the corresponding region of the Brillouin zone.
A parabolic electron band, namely the $\alpha$ band, with its bottom at $\bar{\mathrm{M}}$, is observed.
The Ce~$4f^{1}$ final states are observed as a weak structure between \EF and $E_B \approx 0.3~{\rm eV}$ in the difference between the on- and off-resonance spectra (Appendix E), but are not clearly visible in Fig.~\ref{fig:4}(a), where the intensity of the dispersive $\alpha$ band is strong, which is consistent with the previous resonant ARPES results~\cite{chen2017}.
The dispersion was determined by tracing the peak positions of momentum distribution curves (MDCs) and fitting them with a parabolic function.
The band bottom is located at $E-E_{\rm F}=-0.47~{\rm eV}$ for $x=0$ and $-0.61~{\rm eV}$ for $x=0.25$, i.e., $0.14~{\rm eV}$ higher $E_B$ for $x=0.25$.
The band dispersion for $x=0.25$ closely matches that for $x=0$ after an upward energy shift of $0.14~{\rm eV}$, as shown in Fig.~\ref{fig:4}(b). 
This correspondence suggests that Ni substitution induces electron doping, resulting in a nearly rigid shift of the band structure.
For the other bands ($\beta$ and $\gamma$, shown in Figs.~\ref{fig:4}(c)--\ref{fig:4}(e)), the Fermi-surface contours can be traced for $x=0.25$, but their energy shifts could not be determined owing to the dominant non-dispersive Kondo-resonance component located at \EF.

Figures~\ref{fig:4}(c)--\ref{fig:4}(e) show Fermi-surface maps in the plane containing the $\bar{\Gamma}$, $\bar{\mathrm{X}}$, and $\bar{\mathrm{M}}$ points [see the inset of Fig.~\ref{fig:4}(a)]. 
For $x=0$, two electron pockets around $\bar{\mathrm{M}}$ ($\alpha$ and $\beta$) and small hole pockets near $\bar{\Gamma}$ and $\bar{\mathrm{X}}$ ($\gamma$) are observed. 
For $x=0.25$, the $\beta$ pocket expands, while the $\gamma$ pocket shrinks. 
The areas obtained from the traced contours are shown in Fig.~\ref{fig:4}(f). 
For $x=0$ ($x=0.25$), the electron sheets $\alpha$ and $\beta$ have areas of $0.305$ and $0.236~{\rm \AA}{}^{-2}$ ($0.308$ and $0.416~{\rm \AA}{}^{-2}$), and the hole sheet $\gamma$ has $0.271~{\rm \AA}{}^{-2}$ ($0.156~{\rm \AA}{}^{-2}$).
The total Fermi-surface area, which is the sum of the electron and hole sheets, is 0.697~\AA{}$^{-2}$ for $x=0$ and 0.880~\AA{}$^{-2}$ for $x=0.25$. The increase of the total Fermi surface volume corresponds to an increase of the Drude weight by about 26\% with $x$ in \OC, reflecting the slight high-energy shift of the plasma edge from about 0.9~eV in $x=0$ to about 1.0~eV in $x=0.25$ (Appendix B). 
The Hall coefficient corresponds to the difference between the numbers of electrons and holes; the difference between the areas of the electron and hole sheets is $0.270~{\rm \AA}{}^{-2}$ for $x=0$ and $0.568~{\rm \AA}{}^{-2}$ for $x=0.25$, an increase by a factor of about 2.1. 
This ratio is consistent with the increase in the carrier density reported from the Hall resistivity~\cite{koizumi2026}. 
Assuming that the Fermi surface has no dispersion along $k_{z}$ and using the lattice constant $c$, we obtain the difference between the electron and hole densities as $\sim1.81\times10^{22}~{\rm cm}^{-3}$ for $x=0$ and $\sim3.81\times10^{22}~{\rm cm}^{-3}$ for $x=0.25$. 
These values are about twice those obtained from the Hall resistivity~\cite{koizumi2026}. 
The reason for this discrepancy is considered to be that the present estimate is based on the cylindrical approximation, but this assumption might be too rough because quantum oscillations predict a slight $k_z$ dispersion~\cite{polyakov2012}. 
We therefore compare the change between the compositions rather than the absolute values.

Although \cf hybridization is expected to enlarge the Fermi surface, the resulting change has been reported to be small~\cite{chen2017}; therefore, the observed Fermi-surface change is considered to primarily reflect the change in $D_c$(\EF). 
The Luttinger theorem~\cite{luttinger1960} relates the Fermi-surface volume to the electron number, irrespective of electron interactions.
Thus, the observed increase in the Fermi-surface volume indicates an increase in the number of conduction electrons.
However, the Luttinger theorem determines the carrier density $n$, not $D_c$(\EF) itself.
Whether an increase in $n$ leads to an increase in $D_c$(\EF) depends on the band dispersion and dimensionality.
For example, in a parabolic band, the density of states increases as $E^{1/2}$ in three dimensions, whereas it remains constant in two dimensions.
Considering the quasi-two-dimensional and three-dimensional character of the Fermi surfaces in \CeCoIn~\cite{settai2001}, and based on the observed evolution of the Fermi surface and band dispersion, it is rather natural to expect $D_c$(\EF) to increase with Ni substitution.

\section{DISCUSSION}

\subsection{Position in the Doniach phase diagram}

\begin{figure}[tbp]
  \centering
  \includegraphics[width=\linewidth]{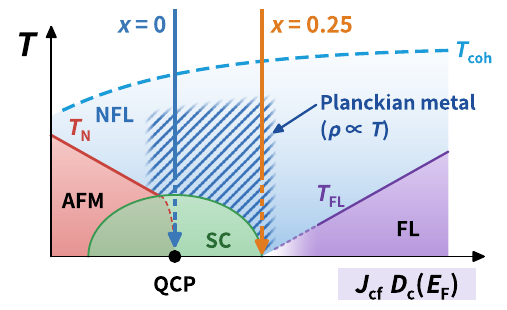}
  \caption{
  Schematic phase diagram of \CeCoInNix as a function of $J_{cf} D_c$(\EF). 
  AFM: antiferromagnetic phase; SC: superconducting phase; NFL: non-Fermi-liquid region; hatched area: Planckian metallic region ($\rho \propto T$), which includes $x=0$ and $0.25$; FL: Fermi-liquid region; QCP: quantum critical point. 
  The arrows indicate the positions of $x=0$ and $0.25$. 
  \CeCoIn is placed at the apex of the SC dome following the zero-field quantum critical point reported from the magnetic Gr\"{u}neisen parameter~\cite{tokiwa2013}.
  }
  \label{fig:5}
\end{figure}

The three measurements evaluate the two factors of $J_{cf} D_c$(\EF) independently. 
Both \OC and HAXPES imply an enhanced hybridization strength $V$, and hence an increase in $J_{cf}$, whereas resonant ARPES results suggest an increase in $D_c$(\EF) with increasing $x$. 
Although $J_{cf}$ and $D_c$(\EF) are inferred from different experimental techniques, their product, $J_{cf} D_c$(\EF), is expected to increase with Ni substitution. 
This result is consistent with the increase of \Tcoh, as determined from the temperature dependence of the electrical resistivity [Fig.~\ref{fig:1}(b)].

Figure~\ref{fig:5} shows the phase diagram of \CeCoInNix expected in this work. 
\CeCoIn lies at the apex of the superconducting dome within the Planckian metallic phase.
The $d$-wave superconductivity in \CeCoIn is generally believed to be mediated by quantum-critical fluctuations~\cite{monthoux2007,sidorov2002,paglione2003}.
According to the Doniach scheme, an increase in $J_{cf} D_c$(\EF) is expected to drive the system further toward the itinerant regime, thereby weakening the antiferromagnetic fluctuations that are considered to promote superconductivity.
This scenario provides a possible explanation for the observed suppression of superconductivity with Ni substitution, as reflected in the decrease in \Tc and the eventual disappearance of superconductivity at $x\sim0.25$~\cite{otaka2016}.
Ni substitution thus suppresses superconductivity while preserving the heavy-fermion character and Planckian metallicity, as the system evolves toward the itinerant regime along the $J_{cf} D_c$(\EF) axis.

\subsection{Hybridization strength and $T$-linear resistivity}

All of our measurements were performed above \Tc (6--300~K), so the superconducting state itself was not probed. 
However, $T$-linear resistivity is observed below \Tcoh for all compositions with $x \leq 0.25$ [Fig.~\ref{fig:1}(b)]~\cite{yokoyama2019,sakai2022,yashiro2024}, indicating that the low-temperature measurements were performed in the Planckian metallic regime throughout the substitution range. 
Although the superconducting condensate has been reported to originate predominantly from the Planckian-scattered conduction channel in an iron chalcogenide~\cite{romero2026}, our results show that the Planckian metallicity persists even after superconductivity disappears at $x=0.25$. 
This indicates that Planckian metallicity alone is insufficient to sustain superconductivity. 
In contrast, the $T$-linear resistivity persists at $x=0.25$, where a Drude tail emerges, suggesting an enhanced scattering rate. 
Moreover, \Tcoh increases with Ni substitution. 
These characteristics suggest that the \cf hybridization affects the Drude shape as well as the scattering mechanism. 
Therefore, our results demonstrate that superconductivity is more sensitive to changes in the electronic structure associated with Ni substitution than the Planckian metallic behavior, which remains robust throughout the substitution range.

\section{CONCLUSION}

We have investigated the electronic structure change in \CeCoInNix across the Ni-induced suppression of superconductivity by optical conductivity, Ce~$3d$ HAXPES, and Ce~$4d-4f$ resonant ARPES. 
With increasing $x$ from $0$ to $0.25$, the mid-IR peak shifts from 75 to 100~meV and the hybridization gap increases; the $f^{0}$ weight increases from $4.0\pm1.7~\%$ to $8.1\pm1.8~\%$ and $n_f$ decreases from $0.967\pm0.018$ to $0.926\pm0.018$; and an electron band around $\bar{\mathrm{M}}$ shifts rigidly by $0.14~{\rm eV}$, and the carrier density increases by about $26~\%$. 
These results suggest that the Ni substitution enhances the \cf hybridization and increases the conduction-electron density, so that $x=0.25$ is located on the itinerant side of the QCP, even though both materials have Planckian metallicity.
This result suggests that the superconductivity can be controlled with the \cf hybridization intensity even in the Planckian metallic region.

\begin{acknowledgments}
We thank staff members of Photon Factory, NanoTerasu, and UVSOR Synchrotron for their support during synchrotron radiation experiments. 
Part of this work was performed at the Photon Factory, KEK (Proposal Nos.~2023G548 and 2024G544), NanoTerasu (Proposal Nos.~2025A9001 and 2025A9046), SPring-8 (Proposal No.~2025B1587), and UVSOR-III (Proposal Nos.~25IMS6652 and 25IMS6014). 
This work was supported by JSPS KAKENHI (Grant Nos. JP23H00090, JP23K03315, JP24K01356, JP24K21197, and JP25K17949).
\end{acknowledgments}

\appendix
\raggedbottom

\section{DETAILED EXPERIMENTAL AND ANALYTICAL METHODS}

\subsection{Optical conductivity}

Temperature-dependent optical conductivity [$\sigma_1(\omega)$] spectra were obtained from the Kramers-Kronig analysis of near-normal reflectivity [$R(\omega)$] spectra with the electric vector along the $c$-plane. 
The \R spectra were measured in the energy range from 8.8~meV to 30~eV. 
In the range $8.8~{\rm meV}-1.5~{\rm eV}$, a Michelson-type Fourier-transform infrared spectrometer (JASCO FT/IR-6100V) was used with a liquid-helium flow cryostat (Oxford Instruments Optistat) at $6-300~{\rm K}$. 
The absolute \R was obtained by the \textit{in situ} gold-overcoating technique~\cite{homes1993}. 
\R spectrum in the range $1.2-30~{\rm eV}$ was measured only at room temperature at the synchrotron radiation beamline BL3B of UVSOR-III, Institute for Molecular Science~\cite{fukui2014}. 
The common \R spectrum above 1.2~eV is adopted to all temperature's spectra as a higher-energy spectrum, and is confirmed not to affect the \OC spectra below 1~eV. 
For the extrapolation, the Hagen-Rubens relation was used on the low-energy side, with the dc conductivity obtained from the measured resistivity or from a Drude fit, and an $\omega^{-4}$ dependence was assumed above 30~eV~\cite{dressel2002}.

The \OC spectra at 10~K were fitted with the Drude--Lorentz model,
\begin{equation}
\sigma_1(\omega) = \varepsilon_0\left[\frac{\omega_{p,D}^{2}\gamma_D}{\omega^{2}+\gamma_D^{2}} + \sum_{j}\frac{\omega_{p,j}^{2}\Gamma_j\omega^{2}}{(\omega_{0,j}^{2}-\omega^{2})^{2}+\Gamma_j^{2}\omega^{2}}\right],
\label{eq:DL}
\end{equation}
where $\omega_{p,D}$ and $\gamma_D$ are the plasma frequency and the scattering rate of the Drude component, and $\omega_{0,j}$, $\Gamma_j$, and $\omega_{p,j}$ are the center energy, width, and plasma frequency of the $j$-th Lorentz oscillator, respectively.

\subsection{Ce~$3d$ HAXPES}

The Ce~$3d$ core-level spectra were measured at the beamline BL09XU of SPring-8~\cite{yasui2023} with $h\nu$ = 7936~eV and a Scienta R4000 analyzer. 
The total energy resolution was $\sim 180~{\rm meV}$, determined from the Fermi edge of Au. 
At this photon energy, the inelastic mean free path estimated with the TPP-2M formula~\cite{tanuma1994} is about 80~\AA{}, so the spectra reflect the bulk electronic states. 
The samples were cleaved \textit{in situ} at $20~{\rm K}$ and measured at that temperature; spectra at $300~{\rm K}$ were also taken for $x~=~0.125$ and $0.25$. 
The In~$3p$ spectra were recorded under identical conditions on the same samples to determine the plasmon loss function (Appendix C).

\begin{figure}[!tb]
  \centering
  \includegraphics[width=0.78\linewidth]{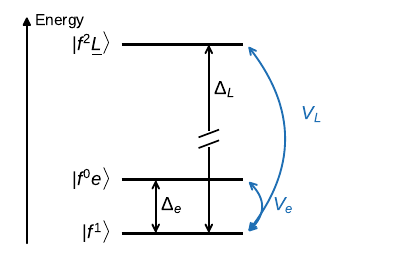}
  \caption{Schematic energy diagram of the configurations in the single-impurity Anderson model. $\Delta_e$ and $\Delta_L$ are the energies of $|f^{0} e \rangle$ and $|f^{2} \underline{L} \rangle$ measured from $|f^{1} \rangle$, and $V_e$ and $V_L$ are the hybridizations between them.}
  \label{fig:9}
\end{figure}

The spectra were analyzed with a single-impurity Anderson model that includes the full atomic multiplets~\cite{gunnarsson1983,imer1987,groot2008}:
\begin{align}
\begin{aligned}
H ={}& \varepsilon_f \sum_{\nu} n_{\nu}^f
      + \frac{U_{ff}}{2} \sum_{\nu \neq \nu'} n_{\nu}^f n_{\nu'}^f \\
     &+ \varepsilon_L \sum_{\nu} n_{\nu}^L
      + \varepsilon_e \sum_{\nu} n_{\nu}^e
      + V_L \sum_{\nu} \bigl(f_{\nu}^{\dagger} L_{\nu} + h.c.\bigr) \\
     &+ V_e \sum_{\nu} \bigl(f_{\nu}^{\dagger} e_{\nu} + h.c.\bigr)
      - U_{fc}\, n_h \sum_{\nu} n_{\nu}^f
      + H_{atom}
\end{aligned}
\end{align}
Here $L$ represents the occupied part of the conduction band, from which an electron can hop into the $4f$ shell ($|f^{1} \rangle \leftrightarrow |f^{2} \underline{L} \rangle$ via $V_L$, where $\underline{L}$ denotes a hole in $L$), and $e$ represents an empty acceptor level, into which the $4f$ electron can hop ($|f^{1} \rangle \leftrightarrow |f^{0} e \rangle$ via $V_e$). 
$U_{fc}$ is the core-hole potential, and $H_{atom}$ contains the $4f-4f$ and $3d-4f$ Coulomb and exchange interactions expressed by Slater integrals and the $3d$ and $4f$ spin-orbit interactions.
The initial-state (1302-dimensional) and final-state (13020-dimensional) Hamiltonians were diagonalized in full, so that the multiplet structure and the configuration mixing were obtained in a single calculation, including the interference terms between amplitudes starting from different configurations. 
Because the configuration weights depend only on the energy differences $\Delta_e$ and $\Delta_L$ between the configurations (Fig.~\ref{fig:9}), $\varepsilon_f$ itself is a gauge degree of freedom and was not varied. 
The fit parameters were $\Delta_e$, $\Delta_L$, $V_e$, $V_L$, and $U_{fc}$; the Slater integrals and spin-orbit parameters were fixed. 
The line spectrum was convolved with a Gaussian (instrumental resolution) and a Lorentzian (core-hole lifetime), and the plasmon loss and a Shirley-type background~\cite{shirley1972} were included in the fit to the whole spectrum. 
The $4f$ occupancy was obtained as $n_f = w_{1} + 2w_{2}$ from the configuration weights $w_{i}$ of the ground state. In the simplified three-configuration limit, $w_{0} \approx 14V_e^{2}/\Delta_e^{2}$, so that $w_{0}$ is controlled mainly by $V_e$ and $\Delta_e$, whereas $V_L$ and $\Delta_L$ mainly control the $f^{2}$ weight~\cite{gunnarsson1983,imer1987}.

\subsection{Ce~$4d-4f$ resonant ARPES}

The Ce~$4d-4f$ resonant ARPES has been measured at BL-28A of the Photon Factory, KEK~\cite{kitamura2022}, BL5U of UVSOR-III, and BL06U of NanoTerasu. 
The photon energy was set to the Ce $4d-4f$ absorption (\hn$=122$~eV), which corresponds to $k_z \approx 7\times(2\pi/c)$, i.e., near the $\Gamma$--X--M plane~\cite{chen2017}. 
The samples were cleaved \textit{in situ} along the $c$-plane and measured at the temperature less than 10~K with a total energy resolution of $\sim~60~{\rm meV}$ and an angular resolution better than $0.1~{\rm deg.}$ 
The energy of \EF was calibrated with the Fermi edge of a gold film in electrical contact with the sample.

The carrier density was estimated from the Fermi-surface areas using Luttinger's theorem~\cite{luttinger1960} in a quasi-two-dimensional approximation, in which each Fermi-surface sheet is assumed as a cylinder along $k_z$. 
For a cross-sectional area $A_{FS}$,
\begin{equation}
n_{cell} = \frac{g A_{FS}}{A_{BZ}},
\label{eq:1}
\end{equation}
where $n_{cell}$ is the carrier density per unit cell, $g~=~2$ is the spin degeneracy and $A_{BZ}~=~(2\pi/a)^{2}$ is the area of the in-plane Brillouin zone (BZ). 
Because the photoelectron escape depth at $h\nu~=~122~{\rm eV}$ is $\sim~5~{\rm \AA{}}$~\cite{seah1979}, the measurement averages over $\Delta k_{z}~\approx~2\pi/5~{\rm \AA{}}~=~1.3~{\rm \AA{}}^{-1}$, which is larger than the BZ height $2\pi/c~\approx~0.83~{\rm \AA{}}^{-1}$. 
The absolute carrier densities therefore contain a systematic error, but this error is common to the two compositions, which were measured under identical conditions; we therefore base the discussion on the comparison between $x~=~0$ and $0.25$.

\section{REFLECTIVITY SPECTRA}

\begin{figure}[!tb]
  \centering
  \includegraphics[width=\linewidth]{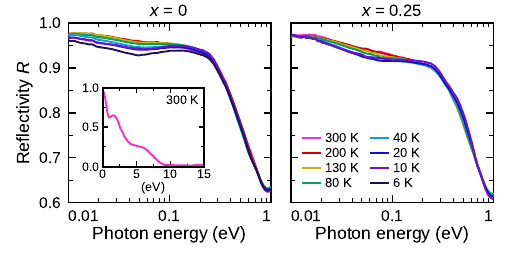}
  \caption{Temperature dependence of the reflectivity spectra \R of \CeCoInNix for $x=0$ (left) and $x=0.25$  (right). Inset: \R spectrum of $x=0$ at 300~K up to 15~eV on a linear energy scale.}
  \label{fig:6}
\end{figure}

Figure~\ref{fig:6} shows the reflectivity spectra used for the Kramers--Kronig analysis. 
The temperature range is 6--300~K for $x=0$ and 10--300~K for $x=0.25$.

\section{PLASMON-LOSS CORRECTION}

\begin{figure}[!tb]
  \centering
  \includegraphics[width=\linewidth]{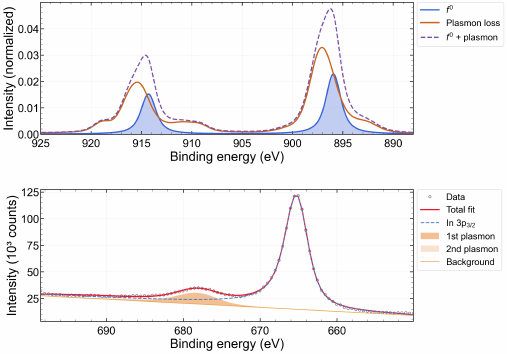}
  \caption{Plasmon-loss correction. Upper: $f^{0}$ component (blue), plasmon-loss component originating from the $f^{1}$ main peak (orange), and their sum (dashed) in the $f^{0}$ region of the Ce~$3d$ spectrum. 
  Lower: In~$3p_{3/2}$ spectrum (circles) and its fit (red); the dashed line is the main peak, and the dark and light shaded areas are the first- and second-order plasmon-loss components.}
  \label{fig:7}
\end{figure}

The plasmon loss function was determined from the In~$3p$ core-level spectrum, which contains no $4f$ contribution, measured on the same sample under identical conditions (Fig.~\ref{fig:7}, lower panel). 
A first-order plasmon-loss component appears $\sim13~{\rm eV}$ above the In~$3p_{3/2}$ main peak. 
The energy separation and intensity ratio obtained here were used as the loss function and convolved with each Ce~$3d$ component. 
As shown in the upper panel of Fig.~\ref{fig:7}, the plasmon satellite of the $f^{1}$ main peak overlaps with the $f^{0}$ component of both $3d_{5/2}$ and $3d_{3/2}$, so that the $f^{0}$ fraction cannot be obtained from the peak areas alone.

\section{CI PARAMETERS}

\begin{figure}[H]
  \centering
  \includegraphics[width=\linewidth]{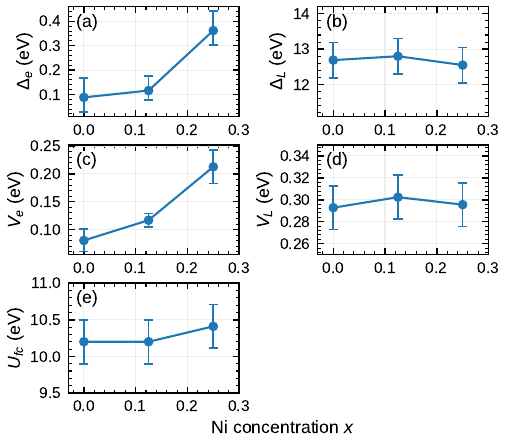}
  \caption{CI parameters as a function of $x$: (a) $\Delta_e$, (b) $\Delta_L$, (c) $V_e$, (d) $V_L$, and (e) $U_{fc}$. 
  The error bars represent the estimated uncertainties.}
  \label{fig:8}
\end{figure}

Figure~\ref{fig:8} shows the $x$ dependence of the parameters obtained from the CI analysis. $\Delta_e$ and $V_e$ increase with $x$, whereas $\Delta_L$, $V_L$, and $U_{fc}$ remain unchanged within the error.

\section{ON- AND OFF-RESONANCE PHOTOEMISSION SPECTRA}

\begin{figure}[H]
  \centering
  \includegraphics[width=\linewidth]{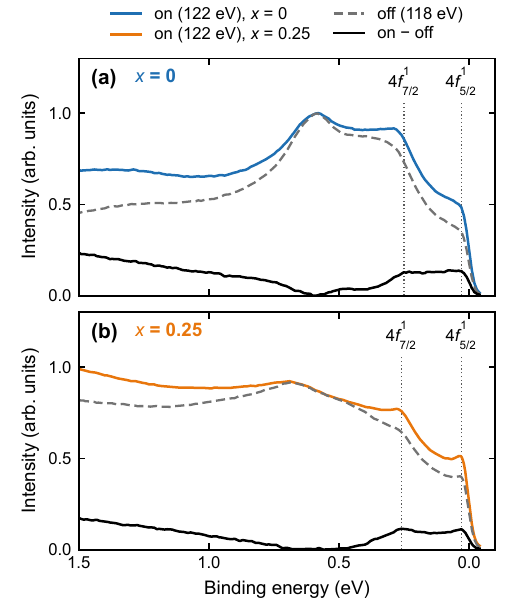}
  \caption{Angle-integrated photoemission spectra of \CeCoInNix at $x=0$ (a) and $0.25$ (b) taken at the on-resonance (\hn$=122$~eV, solid lines) and off-resonance (\hn$=118$~eV, dashed lines) photon energies, and their difference (black lines). 
  The spectra are normalized to the maximum of the on-resonance spectrum. 
  The dotted lines indicate the positions of the Ce~$4f^{1}_{5/2}$ and $4f^{1}_{7/2}$ final states.}
  \label{fig:10}
\end{figure}

Figure~\ref{fig:10} shows the angle-integrated photoemission spectra of $x=0$ and $0.25$ taken at the on-resonance (\hn$=122$~eV) and off-resonance (\hn$=118$~eV) photon energies. 
The off-resonance spectra are normalized at $E_B \sim 0.7~{\rm eV}$ to the corresponding on-resonance spectra to clarify the Ce~$4f$ component. 
In both compositions, the difference spectra have structures just below \EF and at $E_B \approx 0.25~{\rm eV}$, which correspond to the Ce~$4f^{1}_{5/2}$ and $4f^{1}_{7/2}$ final states, respectively. 
The spectrum of $x=0.25$ has a clear peak at \EF compared to that of $x=0$, suggesting more itinerant behavior.

\FloatBarrier
\bibliography{refs}

\end{document}